\documentclass[final,1p,times,sort&compress]{elsarticle}

\usepackage{amssymb}
\usepackage{amsmath}

\usepackage{siunitx}

\journal{Journal of Electron Spectroscopy and Related Phenomena}

\begin{document}

\begin{frontmatter}



\title{Electronic Structure at the Metal-Organic Interface of Discrete NDI-T2 Oligomers on Ag}


\author{Alexander Ehm$^{a,b}$} 

\affiliation{organization={Semiconductor Physics, Chemnitz University of Technology},
            addressline={Reichenhainer Straße 70}, 
            city={Chemnitz},
            postcode={D-09126}, 
            state={Saxony},
            country={Germany}}

\affiliation{organization={Research Center for Materials, Architectures and Integration of Nanomembranes (MAIN), Chemnitz University of Technology},
            addressline={Rosenbergstraße 6}, 
            city={Chemnitz},
            postcode={D-09126}, 
            state={Saxony},
            country={Germany}}

\author{Rukiya Matsidik$^{b,c}$} 

\affiliation{organization={Institute of Chemistry, Chemnitz University of Technology},
            addressline={Straße der Nationen 62}, 
            city={Chemnitz},
            postcode={D-09111}, 
            state={Saxony},
            country={Germany}}

\author{Michael Sommer$^{b,c}$} 

\author{Dietrich R. T. Zahn$^{a,b}$} 

\begin{abstract}
Inverse photoelectron spectroscopy probes the density of unoccupied states that is required for the full characterization of energy band alignment effects at the metal-organic interface. 
In this work, low-energy inverse photoelectron spectroscopy (LEIPES) is employed in conjunction with X-ray and ultraviolet photoelectron spectroscopy (XPS and UPS) to assess the electronic structure as a function of the film thickness of the discrete oligomer T2-(NDI-T2)$_2$ on Ag. The measurements are performed on thin films prepared by spin-coating in ambient conditions, and in their as-cast and thermally crystallized conditions.
XPS is utilized to estimate the organic film thickness and reveals interfacial band bending expressed as a thickness dependent shift by up to 0.6\,eV of the oligomeric core-levels.
Onset energies of the frontier molecular orbitals probed by the combination of UPS and LEIPES indicate bandgap narrowing at the lowest coverages, likely induced by image charge effects. 
With increasing thickness, energy shifts are observed that imply interfacial band bending. The determined ionization energy and electron affinity deviate by 0.02\,eV and 0.01\,eV from values measured by cyclic voltammetry - about an order of magnitude more precise than suggested by the spectral resolutions. Thermally crystallized films express a behavior similar to the as-cast condition, with only a small increase in the average ionization energy. However, an improved resolution of spectral features is achieved.
The results illustrate the capability of combined photoelectron and inverse photoelectron spectroscopy to resolve interfacial energy band alignment effects, and underline the prevalence of such effects even under non-ideal conditions of sample preparation.
\end{abstract}

\begin{graphicalabstract}
\end{graphicalabstract}

\begin{highlights}
\item LUMO of discrete NDI-T2 oligomer probed by low-energy IPES
\item Thickness-dependent band bending is observed at the oligomer/Ag interface
\item Ultrathin films show a narrowing of the transport bandgap
\item Interface effects persist in films prepared under ambient conditions
\end{highlights}

\begin{keyword}
Low-energy inverse photoelectron spectroscopy \sep metal-organic interface \sep NDI-T2 oligomer \sep energy-level alignment \sep transport bandgap


\end{keyword}

\end{frontmatter}



\section{Introduction}

\begin{figure}[h]
    \centering
    \includegraphics[width=1\linewidth]{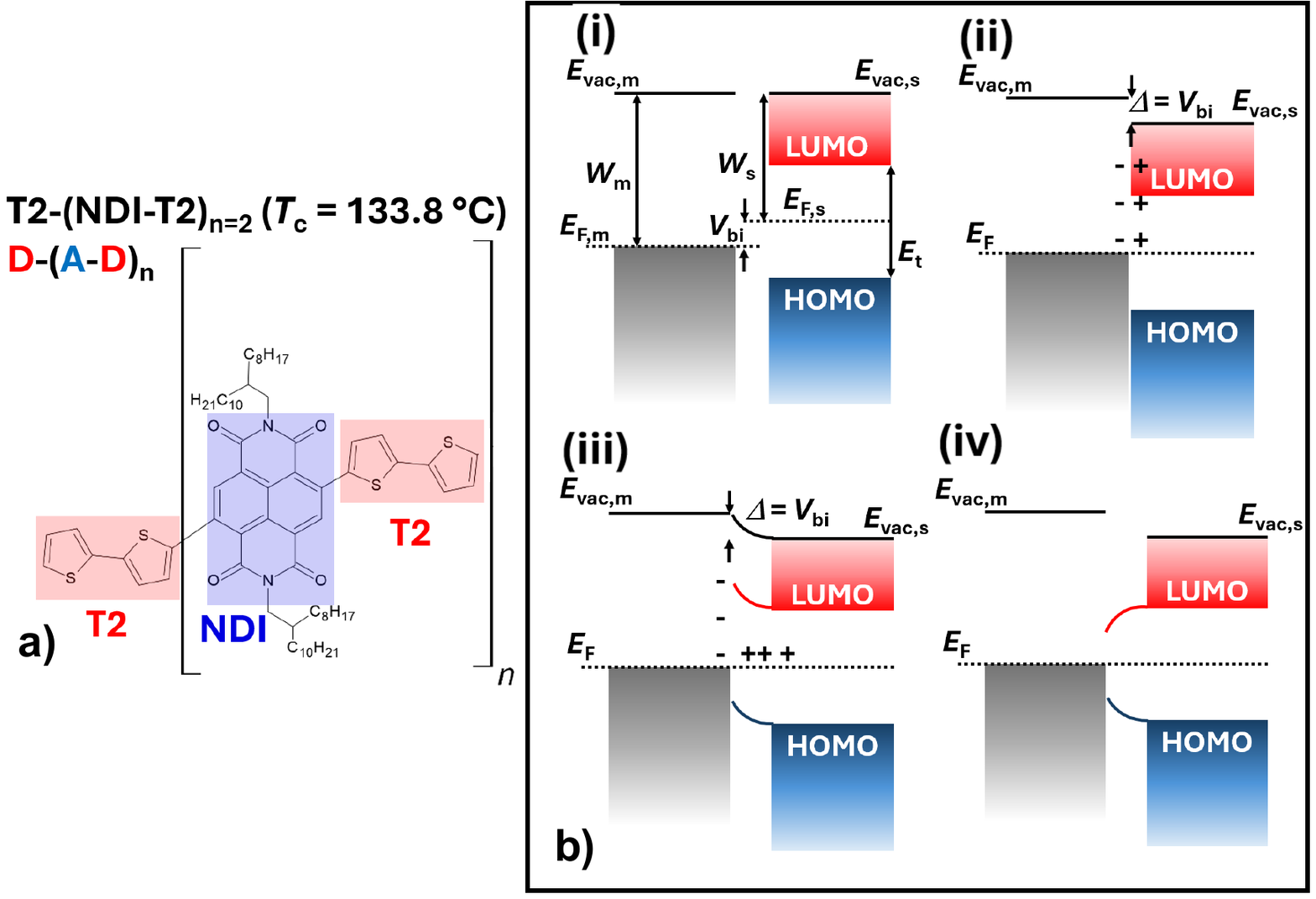}
    \caption{a) the molecular structure of the discrete oligomer T2-(NDI-T2)$_n$ highlighting the electron donating (D) T2 and electron accepting (A) NDI units. b) Schematic of the metal-organic contact formation after \cite{scottMetal2003}. (i) the metal and organic semiconductor before contact with equal vacuum levels $E_{\text{vac,m}}$ and $E_{\text{vac,s}}$ and showing the two Fermi levels $E_{\text{F,m}}$ and $E_{\text{F,s}}$ and transport bandgap $E_{\text{t}}$. The difference between work functions $W_{\text{m}}$ and $W_{\text{s}}$ defines the built-in potential $V_{\text{bi}}$. (ii) the extreme case where the formation of an interfacial dipole layer accommodates the difference. (iii) the extreme case where the vacuum levels align at the interface and the difference is accommodated across a charged depletion layer. (iv) extreme case (ii) but additionally including the transport bandgap narrowing caused by the image charge effect.}
    \label{fig:intro}
\end{figure}

It is often quoted that "the interface is the device" \cite{kroemerNobel2001}. Coupling of the electronic structures of two materials gives rise to an electronic system that is not necessarily described by the characteristics of the isolated constituents alone. Effects such as charge redistribution, interface dipoles, image charge, or charge transfer can induce energetic alignment of electronic states that reaches far into a layer and potentially defines the performance of the final device.
Since 50 years, the combination of photoelectron spectroscopy (PES) and inverse photoelectron spectroscopy (IPES) provides direct means towards the full picture of how the interfacial energetics shape the functionality of a device, by measuring the density of occupied and unoccupied states (DOOS and DOUS) near the band edges of semiconductors, respectively \cite{doseVUV1977}.
The metal-organic interface has been intensively studied towards such an understanding \cite{scottMetal2003,zahnTransport2006, haiduTransportBandGap2014,hiroseChemistry1996,roccoUnoccupied1990,aiharaMetal2021}. Ultraviolet photoelectron spectroscopy (UPS) allows measurement of the highest occupied molecular orbital (HOMO) onset, the organic semiconductor equivalent to the valence band edge, while IPES enables the direct measurement of the lowest unoccupied molecular orbital (LUMO) onset, equivalent to the conduction band edge, in the condensed state. Their energetic separation defines the single-particle or transport bandgap $E_{\text{t}}$ that is a fundamentally important parameter for organic semiconductors. While the transport bandgap can readily be approximated by the optical bandgap in the case of inorganic semiconductors, these two parameters are significantly different in organic semiconductors. Since the electron-hole pairs formed during photo-excitation are typically localized at individual molecular sites or chains of conjugated polymers, the corresponding exciton binding energy can be more than one order of magnitude larger than thermal energies at room temperature \cite{knupferExciton2003}. In order to separate the charges and allow, for instance, charge extraction from the photoactive layer of an organic photovoltaic cell, an energy equivalent to the transport bandgap needs to be provided. The exciton binding energy can be estimated by the difference of the transport bandgap and the optical bandgap of an organic semiconductor \cite{hillChargeseparation2000}.
If a thin organic film on a metal substrate is considered instead of a  bulk organic crystal, electrostatic screening effects from the metal substrate can distort the electronic structure of the organic semiconductor. A summary of the ideal metal-organic interface energy alignment adopted from ref. \cite{scottMetal2003} is depicted in Figure \ref{fig:intro}b. Before contact (i) the vacuum levels of the metal and organic are considered equal such that there is an offset between the respective Fermi levels. This is the so-called built-in potential $V_{\text{bi}}$. Upon contact, the Fermi levels align and the energy difference due to the built-in potential occurs in form of a vacuum level offset. Two extreme cases are then considered: (ii) the entire difference is accommodated by the formation of an interface dipole layer or (iii) the vacuum levels align at the interface and the difference is accommodated by the formation of a charged depletion layer, typically stretching hundreds of nanometers into the organic film. Lastly, the image charge potential caused by an attractive image force acting on a charged molecule at the metal-organic interface needs to be taken into account (iv) \cite{twarowskiEnergy1982}. This effect may overlay either of the extreme cases. 
The occurence of such effects has been directly verified using electron spectroscopy \cite{knupferElectronic2004}.

A challenge for the measurement of the density of unoccupied states (DOUS) of organic materials using IPES, is the damage caused by the electron beam with relatively high electron kinetic energies of about 10\,eV \cite{tsutsumiUnoccupied2002, liImpact2014}. Low-energy inverse photoemission spectroscopy (LEIPES), combines near-UV sensitive photomultiplier tubes with high-transmittance near-UV bandpass Bragg filters. This combination allows to limit electron kinetic energies to less then 5\,eV and significantly mitigate electron beam damage while also improving spectral resolution \cite{yoshidaPrinciple2015}.
Further improvement in the precision of the LUMO determination using LEIPES was achieved by a statistical evaluation of measurements at various organic film thicknesses and using various bandpass energies \cite{sugieDependenceExcitonBinding2023}.
The introduction of this new approach for IPES also led to a re-evaluation of previously studied metal-organic systems to sharpen the view on the relevant interfacial energetic alignment effects. For instance, the energy band alignment at interfaces of PTCDA with atomically flat Ag(111) and Au(111) surfaces could be discriminated into its image charge, electronic polarization energy, and electrostatic energy components \cite{aiharaMetal2021}.

In the meantime, the zoo of organic semiconductors has substantially increased in size, and in terms of organic photovoltaics (OPV), the class of non-fullerene acceptors (NFA) and suitable polymer donors have emerged. These are conjugated molecules, relatively large in size and constituting side-chains to optimize them for solution-based processing. Such optimization led to improved crystallinity and film formation that enabled the now more than 20\,\% power conversion efficiency records in OPVs \cite{arminHistory2021, zhangRenewed2022, chenOrganic2025, jiangNonfullerene2024}. On the other hand, due to their size and complexity, these molecules cannot be deposited in ultra-high vacuum (UHV) conditions by thermal evaporation. The only alternative are solution-based deposition techniques carried out in ambient or at best in inert-gas-filled chambers. The resulting difficulty to prepare closed ultra-thin layers and the presence of adventitious carbon species on the sample surface can complicate the observation of interfacial energy alignment.

Here, we investigate thin films of the discrete oligomer T2-(NDI-T2)$_2$ \cite{matsidikEvolutionLengthDependentProperties2023} deposited on Ag substrates via spin coating under ambient conditions. The molecules are akin to the well known polymer NFA P(NDI2OD-T2) or N2200 \cite{guoConjugated2008a,chenNaphthalenedicarboximide2009a,fabianoOrientationDependent2013,yanHighmobility2009,qiSolution2012a}, in that they consist of the same monomers naphthalene diimide (NDI) and bithiophene (T2), as well as the same 2-octyldodecyl side chains. Their molecular structure is shown in Figure \ref{fig:intro}a). They are synthesized with a defined chain length, here $n=2$. This eliminates the molecular weight distribution, as well as batch-to-batch variation in average molecular weight that are common in polymer semiconductors and can affect their electronic and optical properties \cite{nahidUnconventional2017, porzioPacking2014,leiControlling2017}.
In a previous study, we investigated their thermal crystallization behavior on SiO$_2$/Si substrates using optical spectroscopy \cite{ehmUniaxial2025}. The formation of up to micrometer-sized crystallites and molecular alignment parallel to the surface were observed upon thermal annealing above their crystallization temperature in N$_2$ atmosphere.
In this work, we evaluate to what extent thermal crystallization of films of the discrete oligomer T2-(NDI-T2)$_2$ deposited on polycrystalline Ag causes measurable adaptation in the electronic structure and interfacial energy alignment. To that end, we perform X-ray and ultra-violet photoelectron spectroscopy (XPS and UPS) and LEIPES on thin films of T2-(NDI-T2)$_2$/Ag for a series of organic film thicknesses starting with values as low as 2\,nm and in the as-cast and thermally crystallized conditions. After thermal crystallization of the organic film, we identify small corrections to the frontier molecular orbital onset positions on the edge of significance but otherwise a behavior very similar to the as-cast film. However, we observe an improvement in spectral quality of the frontier molecular orbital measurements and a smaller spread of the derived parameters. We associate this with better defined average molecular orientation or general electronic structure due to the higher degree of crystallinity, as well as with a removal of volatile adsorbates through the additional annealing steps. Altogether, we report the first characterization of the electronic structure of T2-(NDI-T2)$_2$ and its interface with Ag using electron spectroscopy and good agreement with HOMO and LUMO positions determined from cyclic voltammetry (CV). For the thinnest layers, we observe narrowing of the transport bandgap typically associated with image charge effects, and otherwise interfacial band bending.

\section{Experimental Details}
\label{sec:Experimental}

\subsection{Sample Preparation}
\label{subsec:SamplePrep}
The discrete oligomer T2-(NDI-T2)$_2$ studied in this work was synthesized as described in ref. \cite{matsidikEvolutionLengthDependentProperties2023}.
Organic thin films were deposited onto polycrystalline Ag by spin-coating from solution in $\geq 99.9$\,\% chloroform under ambient conditions. The substrates consist of a polycrystalline Ag layer with a thickness of at least 100\,nm on Si and were cleaned by successive sonication in acetone, ethanol and DI water before depositing the molecules.
In order to achieve controlled and varying thicknesses of the organic layers, the solute concentration was varied between 0.5 - 3\,g/L. The spin-coating speed and acceleration were 5000\,rpm and 1250\,rpm/s, respectively, for all samples.
Oligomer films studied in the as-cast condition were transferred into ultra-high vacuum (UHV) directly after deposition. 
Sample annealing was carried out in a N$_2$ filled glove box at 145\,$^\circ$C. Annealed samples were transferred from the glove box to UHV immediately after cooling down.
For these samples an additional annealing step in UHV was carried out at 130\,$^\circ$C to desorb volatile adsorbates.

\subsection{Photoelectron Spectroscopy Measurements}
\label{subsec:ExpPES}

Ultraviolet and X-ray photoelectron spectroscopy (UPS and XPS) measurements were carried out in separate UHV systems on all samples, including reference Ag substrates. All XPS measurements were performed in a ESCALAB 250Xi setup by Thermo Fisher Scientific with a base pressure of $1 \cdot 10^{-10}$\,mbar and a monochromated Al-K$\alpha$ X-ray source.  XPS spectra of Ag3d, C1s, O1s, N1s, S2p core levels at a pass energy of 20\,eV, as well as survey spectra at a pass energy of 200\,eV, were measured directly after film deposition and after the UPS and LEIPES measurements. For the annealed samples, additional XPS measurements were carried out right after the annealing procedure. As the UPS/LEIPES chamber and the ESCALAB 250Xi setup are located in the same laboratory right next to each other, transfer times between the two chambers were kept at a minimum.
UPS measurements were performed using He-I excitation from a He discharge lamp and a Phoibos 150 hemispherical analyzer with a 1D delay-line detector by Specs. The base pressure was $4 \cdot 10^{-10}$\,mbar and the He pressure during measurements was $3 \cdot 10^{-8}$\,mbar in the analysis chamber. The secondary-electron cut-off (SECO) was measured at 5 different sample biases of -5\,V, -8\,V, -10\,V, -15\,V, and -20\,V. All UPS measurements were performed at a pass energy of 1\,eV, and before and after LEIPES measurements.

\subsection{Low-Energy Inverse Photoelectron Spectroscopy Measurements}
\label{subsec:ExpLEIPES}

Low-energy inverse photoelectron spectroscopy measurements were performed in the isochromatic mode on a home-built setup designed after ref. \cite{yoshidaPrinciple2015}, using a home-built electron gun designed after ref. \cite{erdmanLowvoltage1982}. 
Electron emission was accomplished by a low-temperature BaO cathode by Kimball Physics. Near-UV photon detection was facilitated with a solar-blind R2078 photomultiplier tube by Hamamatsu. 
Photon energy selection at various wavelengths was realized with bandpass filters by Edmund Optics and AHF analysentechnik AG, with nominal central wavelengths at 220\,nm, 250\,nm, 254\,nm, 260\,nm, and 266\,nm. All bandpass filters have a nominal full-width at half-maximum of 10\,nm.
During the LEIPES measurements, the cathode was kept at a constant voltage of -20\,V and a decelerating sample bias was used to set the electron energies at the sample surface. Simultaneous to each acquisition, the electron current at the sample is measured and integrated over the acquisition time to monitor the electron beam characteristic.
Electron kinetic energies were kept below 5\,eV and the electron current was kept at 1 - \SI{2}{\micro\ampere}, to limit damage to the organic films.
The spectral resolution of the LEIPES setup was determined to be 0.3 eV via the spectral broadening of the Fermi edge of a clean polycrystalline Ag substrate. 

\section{Results and Discussion}
\label{sec:Results}

\subsection{XPS Analysis}
\label{subsec:ResultsXPS}

XPS measurements of the oligomer thin films served three main purposes: monitoring their chemical structure and stability, estimating the organic film thickness as the surface coverage, and identifying possible interfacial band bending effects of the characteristic core-levels.

\subsubsection{Chemical Analysis of T2-(NDI-T2)$_2$/Ag}

\begin{figure}[h]
    \centering
    \includegraphics[width=1\linewidth]{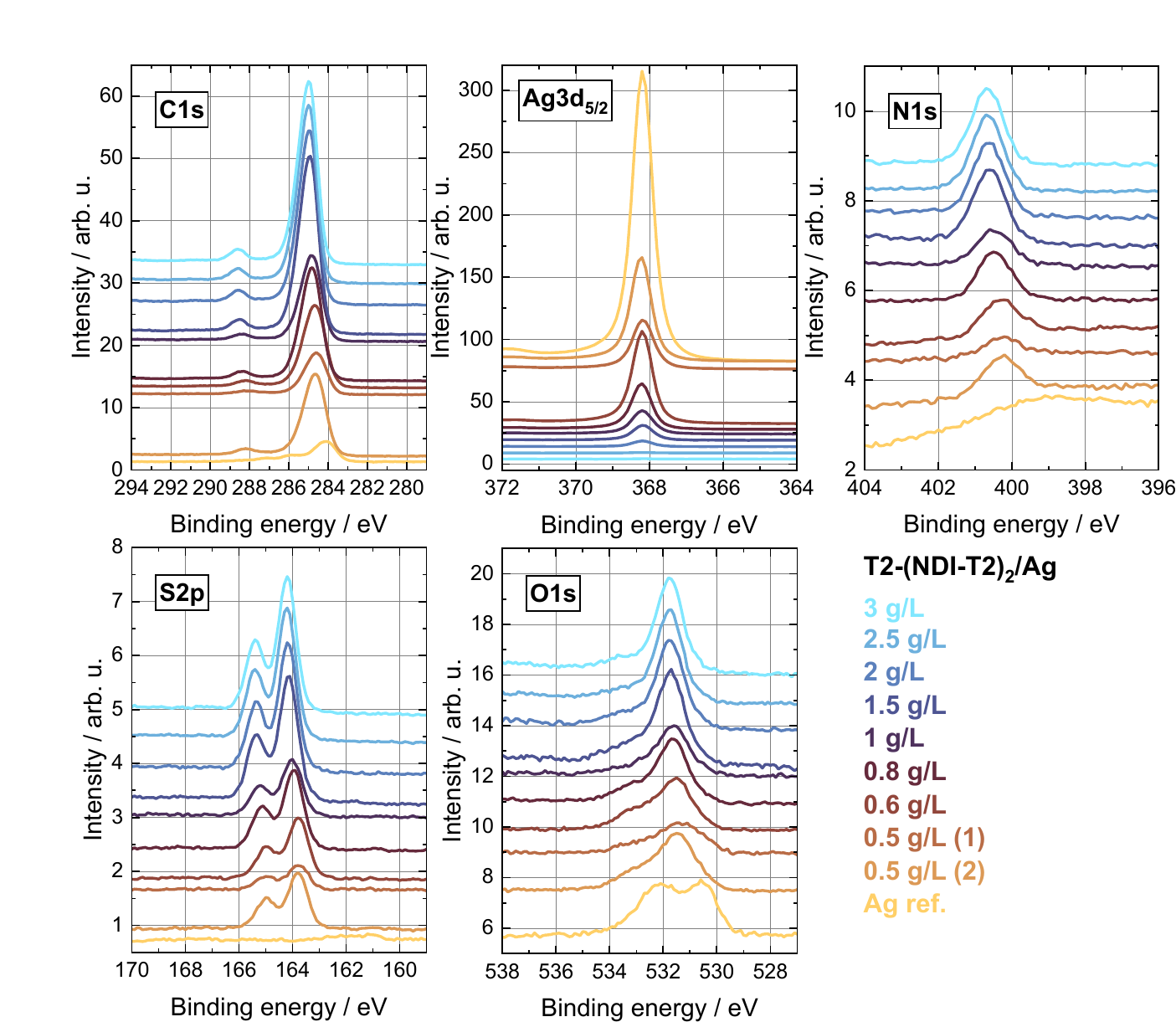}
    \caption{Exemplary high-resolution XPS spectra of C1s, Ag3d$_{5/2}$, N1s, S2p, and O1s core-levels of T2-(NDI-T2)$_2$ spin-coated onto Ag substrates at different solvent concentrations, and of an Ag reference substrate. Relative intensities are as measured in $10^3$\,counts per second but offset to display the spectra in order of the solute concentration during film deposition.}
    \label{fig:CompHRXPS}
\end{figure}

Figure \ref{fig:CompHRXPS} shows exemplary high-resolution XPS spectra of T2-(NDI-T2)$_2$ spin-coated onto Ag substrates at different solute concentrations. 
As the sample preparation was mostly performed in ambient conditions, oxidation of Ag and the presence of adventitious carbon are unavoidable. However, the emergence of N1s and S2p peaks after oligomer deposition, in contrast to the nitrogen free and nearly sulfur-free reference substrate, serves as a first indicator of a successful deposition. The reduction of the Ag3d$_{5/2}$ intensity with increasing solute concentration verifies the tunability of the coverage. 
Furthermore, the lineshape of C1s and O1s spectra after deposition is for all concentrations distinctly different from the adventitious carbon and surface oxide features. The C1s intensities are also much larger, even at the lowest concentrations used, than the adventitious carbon features in the reference substrate. This indicates that most of the C1s intensity after the organic deposition originates from the oligomer films. Similarly, there is a small S2p doublet observable at 160 - 163\,eV for the Ag reference, likely corresponding to sulfide contamination from the ambient. Its intensity is fully overshadowed by the oligomeric S2p doublet after deposition.
The broad feature in the N1s spectrum of the Ag reference is a loss feature from the nearby Ag3d core-levels.

\begin{figure}[h]
    \centering
    \includegraphics[width=1\linewidth]{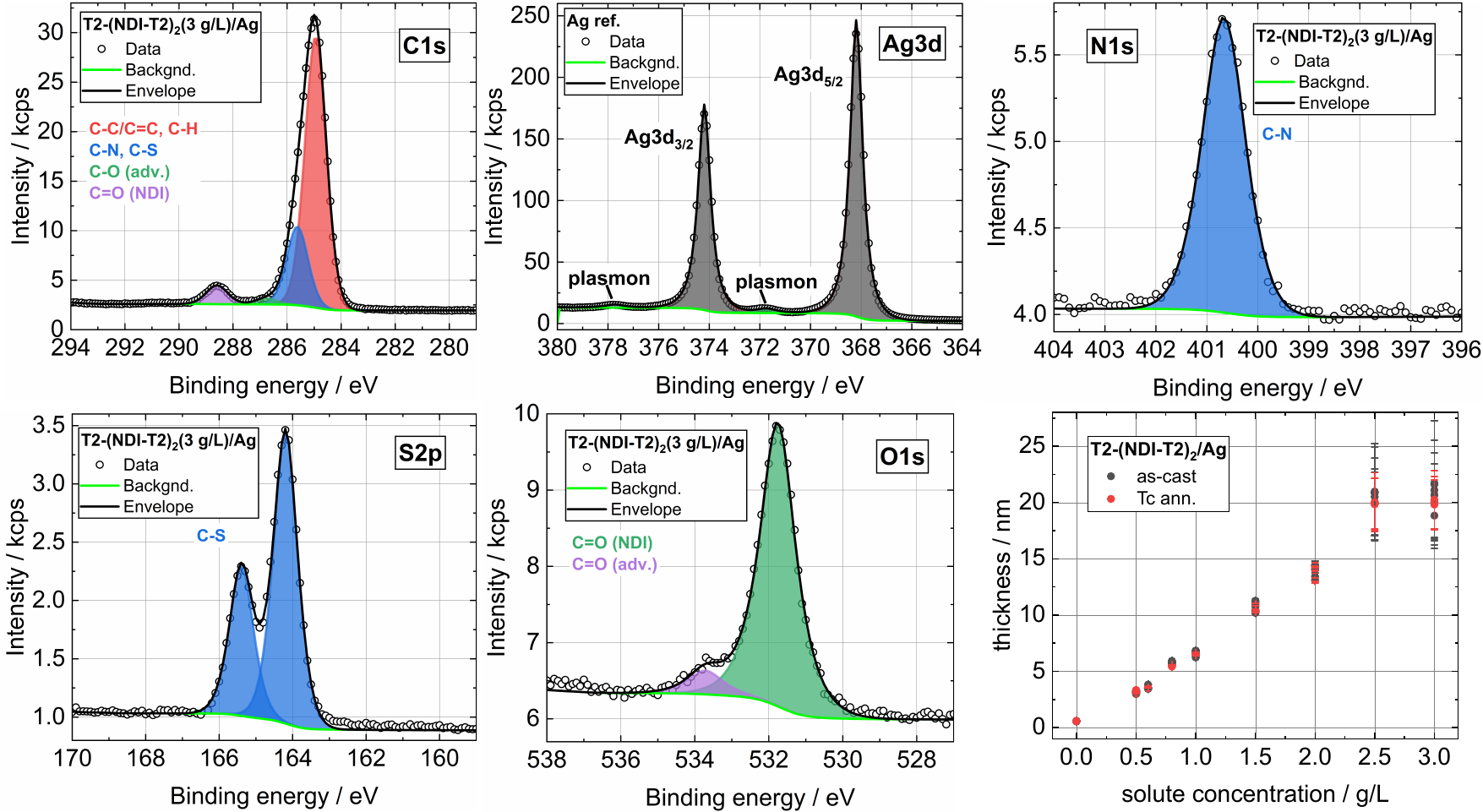}
    \caption{Exemplary fits and peak assignments of the measured high resolution XPS spectra. C1s, N1s, S2p, and O1s spectra are chosen from a high oligomer coverage sample, while Ag3d is chosen from the Ag reference substrate. The bottom right diagram shows the film thickness determined using Equation \ref{Eq:Jablonski} in dependence on the T2-(NDI-T2)$_2$ concentration during spin-coating.}
    \label{fig:XPSFits}
\end{figure}

Figure \ref{fig:XPSFits} shows exemplary fits of the measured core-levels. C1s, N1s, S2p, and O1s are shown for a sample with high coverage of the oligomer T2-(NDI-T2)$_2$, to highlight the observed chemical components of the molecule. For Ag3d, the Ag reference substrate is shown as an example, since the Ag3d intensity is very weak for a high oligomer coverage. A Voigt function is used for each peak together with the Smart background of the Thermo Avantage software (v5.962) that is based on a Shirley background with the additional constraint that the background must not be higher than the experimental data \cite{thermo_avantage}. The same chemical components were assumed for all coverages and mostly led to satisfactory fits. Only for N1s, an additional background component had to be assumed at low oligomer coverage, to account for the presence of the Ag3d loss feature.

The main C1s component in Figure \ref{fig:CompHRXPS} is positioned at typical energies of C-C, C=C and C-H bonds, belonging mostly to the 2-octyldodecyl side chains and aromatic rings of the oligomers. A minor contribution from adventitious carbon cannot be excluded. The peak at 285.6\,eV is assigned to the C-N and C-S bonds of the NDI and T2 units, respectively. The highest energy peak is assigned to the C=O bonds of the NDI unit. The assignment of a C-O bond to the peak at 286.7\,eV suggests the presence of some amount of adventitious carbon on the sample surface. In the N1s, S2p, and O1s spectra the corresponding bonds can be assigned as well. 
In terms of stoichiometry, S2p, N1s, and O1s spectra are best suited for comparisons. The C1s spectra likely have multiple overlapping contributions from adventitious carbon, as well as a large amount of C-C and C-H bonds from the 2-octyldodecyl side chains that cannot be reliably deconvoluted.
However, considering atomic percentages, a 1:1 ratio between the C1s and O1s peaks assigned to the C=O bonds on NDI is determined from our fit.
The atomic percentage ratio of the N1s and S2p peaks is 1:1.5, matching exactly the ratio of nitrogen to sulphur atoms per molecule.

The Ag3d spectra can be fitted with a single doublet of Lorentzian shaped peaks, as the chemical shift between pure Ag and its oxide and sulfide peaks is likely too low to be spectrally resolved. However, for the reference sample and at low oligomer coverage, the plasmon loss features shifted by approximately 3.5\,eV from the main Ag3d peaks are observable and were included in the fit.
No significant changes in the chemical constitution were found after thermal crystallization of the oligomer films.

\subsubsection{Oligomer Film Thickness Estimation}

The oligomer film thickness $t$ is estimated from a method \cite{jablonskiEvaluationProceduresOverlayer2019} where the intensities of a substrate core-level $I_s(t)$ and a core-level from a homogeneous overlayer $I_f(t)$ are considered. Here, their intensity ratio is

\begin{equation}
    \dfrac{I_f(t)}{I_s(t)} = R_{\infty} \dfrac{1-\exp{[-t/L_{f}(E_{f})\cos{\alpha}]}}{\exp{[-t/L_{f}(E_{s})\cos{\alpha}]}}
    \label{Eq:Jablonski}
\end{equation}

where $R_{\infty} = I_{f}^{\infty}/I_{s}^{\infty}$ is the intensity ratio of the core-levels measured at infinite thickness, $L_f(E)$ is the effective attenuation length of electrons passing through the overlayer at the respective core-level kinetic energies, and $\alpha$ is the photoelectron collection angle.
$R_{\infty}$ and $L_f(E)$ are calculated using the methods and formulas of Cumpson and Seah \cite{cumpsonElastic1997a}, which are implemented in the XPS analysis software Thermo Avantage by Thermo Fisher Scientific. 
For the calculation of the oligomer film thickness, we considered the intensity ratio of the C1s features belonging to the oligomers, and the Ag3d doublet. Moreover, the intensities were normalized to the photo-ionization cross sections taken from ref. \cite{yehAtomic1985}.
Since Equation \ref{Eq:Jablonski} is a non-linear equation with one unknown, numerical methods were employed to solve for the film thickness $t$.
Results for thin films of T2-(NDI-T2)$_2$ are shown in the bottom right diagram of Figure \ref{fig:XPSFits}. The determined film thickness is plotted in dependence on the T2-(NDI-T2)$_2$ concentration in solution during spin-coating. Moreover, we compare the determined thickness of films in the as-cast condition and after thermally annealing the same films at 145\,$^\circ$C in N$_2$ atmosphere.
The error bars are estimated from error propagation of the mean standard error of the core-level fit. Since only little Ag3d intensity is measured at the highest concentrations, and due to the exponential functions in Equation \ref{Eq:Jablonski}, this leads to inflated uncertainties of thicknesses above 20\,nm.
Otherwise, a reliable relation between solute concentration and coverage, as well as preservation of the determined coverage after thermal annealing are established for spin-coated T2-(NDI-T2)$_2$/Ag samples. Also, coverages below 5\,nm are readily achievable, which is important for the observation of interfacial effects on the electronic structure.

\subsubsection{Band Bending Effects in T2-(NDI-T2)$_2$ Core-levels}

\begin{figure}[h]
    \centering
    \includegraphics[width=1\linewidth]{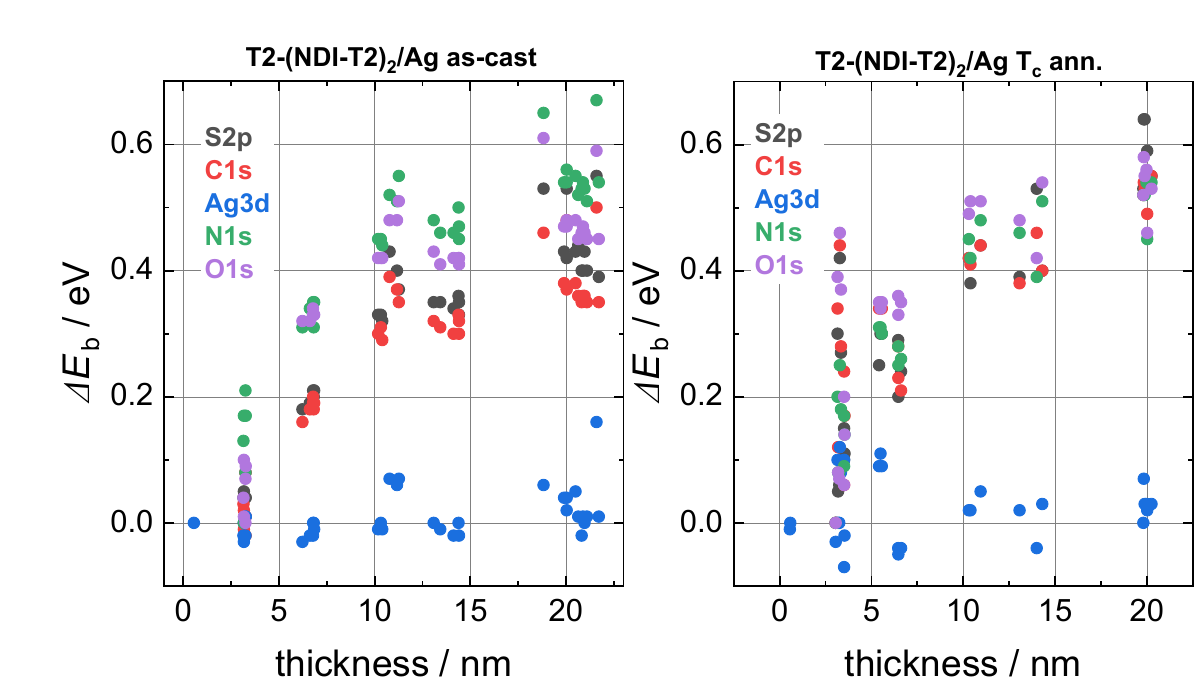}
    \caption{Binding energy offset of S2p, C1s, Ag3d, N1s, and O1s core-levels in dependence on the thickness of as-cast (left) and $T_\text{c}$ annealed (right) T2-(NDI-T2)$_2$ films on Ag.}
    \label{fig:XPSbandbend}
\end{figure}

Revisiting Figure \ref{fig:CompHRXPS}, a notable shift of the C1s, N1s, O1s, and S2p spectra can be observed in dependence on the solute concentration and thus the film thickness. The position of Ag3d, on the other hand appears stable.
Figure \ref{fig:XPSbandbend} summarizes this behavior for as-cast and T$_\text{c}$ annealed T2-(NDI-T2)$_2$ films. It shows the binding energy offset $\Delta E_b$ of the primary peak of the respective core-levels in dependence on the film thickness. For Ag3d, the reference position is the binding energy measured on the Ag reference substrate. All others are referenced to the binding energy measured on the film with the lowest T2-(NDI-T2)$_2$ coverage.

For as-cast T2-(NDI-T2)$_2$ the shift occurs gradually with increasing film thickness, and starts to saturate around 10\,nm. There are some outliers but the clustered points also show a trend that the maximum shift is smallest for C1s, followed by S2p and O1s and is largest for N1s. The average shift and their standard deviations of the thickest films are for C1s $0.39 \pm 0.05$\,eV, for S2p $0.45 \pm 0.06$\,eV, for O1s $0.49 \pm 0.05$\,eV, for N1s $0.56 \pm 0.05$\,eV, and for Ag3d $0.03 \pm 0.05$\,eV. One reason for this trend lies within the sampling depth, which increases with decreasing binding energy. So, C1s is probed as if the film was slightly thinner than, for instance, for N1s. An additional shift of the N1s peak could originate from additional charge transfer or final-state contributions arising from specific screening of the core hole in the electron-accepting NDI unit. 

Notably, after thermal crystallization, the distribution of the energy shift becomes narrower for the different core-levels. The average shift and their standard deviations of the thickest crystallized films become for C1s $0.53 \pm 0.02$\,eV, for S2p $0.58 \pm 0.05$\,eV, for O1s $0.53 \pm 0.04$\,eV, for N1s $0.52 \pm 0.03$\,eV, and for Ag3d $0.03 \pm 0.02$\,eV. Therefore, the sampling-depth dependence becomes less significant, likely due to a homogenization of the electronic environment. 
In contrast, there is a much broader distribution of binding energy shifts at the lowest thickness near 3\,nm. Thermal annealing causes the formation of micrometer-sized crystallites \cite{ehmUniaxial2025}. This may cause some material redistribution in the film and thus more thickness variation and pinholes. Since the used method of thickness estimation rather measures the coverage and does not account for gaps in the material, the local thickness at each crystallite could be underestimated in this case. At lower thicknesses the slope of the energy shift in Figure \ref{fig:XPSbandbend} also is much larger, such that a small offset in thickness may cause a significant offset in the energy shift.

\subsection{Band Alignment Effects in Frontier Molecular Orbitals}

While XPS is useful for the verification of the chemical integrity of the molecular films and for film thickness estimation, the electronic properties relevant for device fabrication are rather given by the position of the frontier molecular orbitals.
The highest occupied molecular orbital (HOMO) is readily probed by UPS, while LEIPES enables the determination of lowest unoccupied molecular orbital (LUMO) position.
These are both measured for the same variety of film thicknesses as estimated from XPS to identify energy shifts close to the metal-organic interface.

\begin{figure}[h]
    \centering
    \includegraphics[width=1\linewidth]{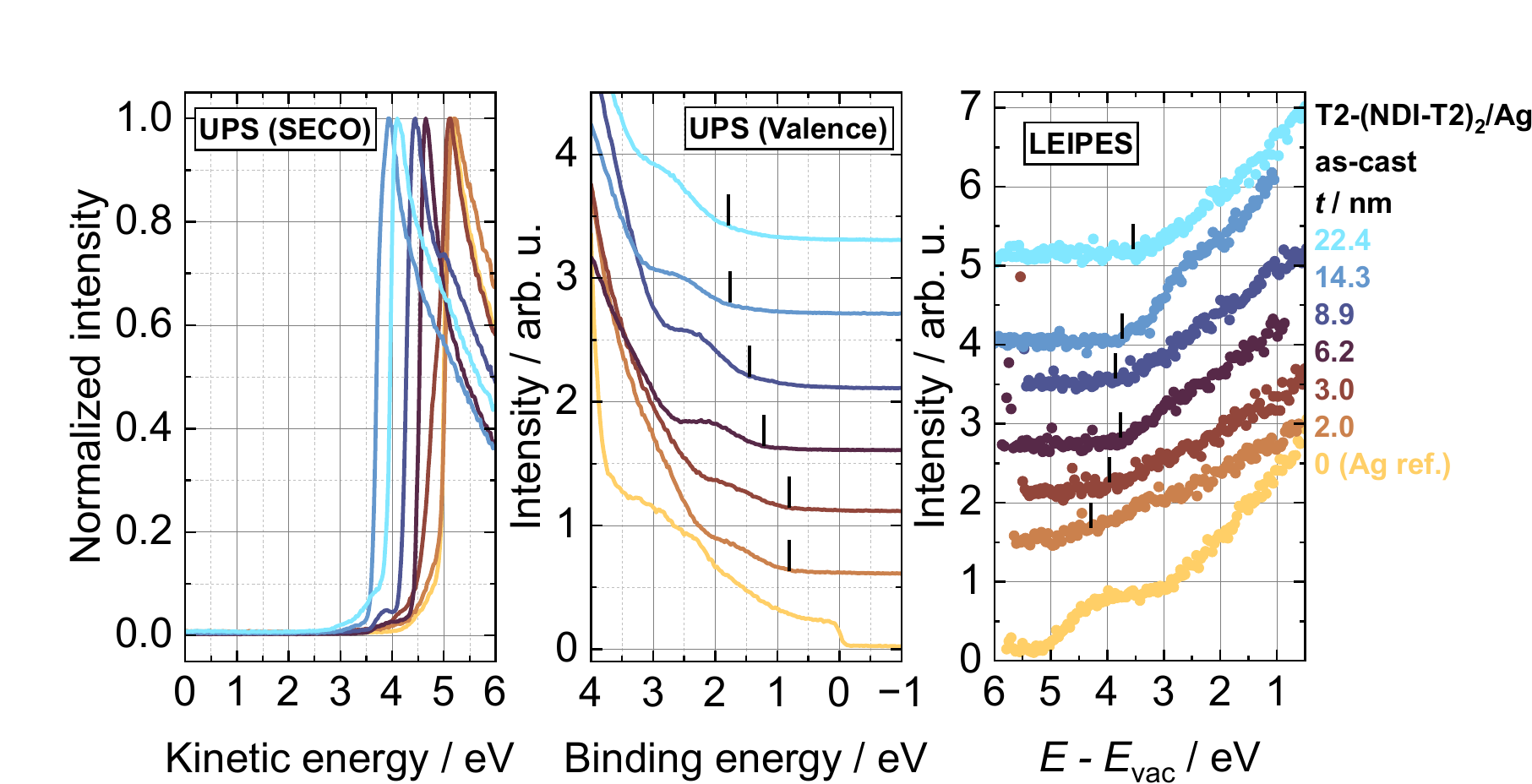}
    \caption{Comparative UPS and LEIPES spectra of as-cast T2-(NDI-T2)$_2$/Ag at various film thicknesses. The black bars indicate HOMO and LUMO onset positions.}
    \label{fig:CompUPSLEIPES_TNT2ac}
\end{figure}

Exemplary UPS and LEIPES spectra of as-cast T2-(NDI-T2)$_2$/Ag are shown in Figure \ref{fig:CompUPSLEIPES_TNT2ac}. Reference spectra of Ag are shown for comparison.
After the deposition of T2-(NDI-T2)$_2$, the Ag Fermi edge is not visible anymore, and a small feature corresponding to the HOMO of the oligomer appears. With increasing film thickness, the feature moves away from the Fermi edge.
At the same time, the SECO moves to lower kinetic energy, meaning that the distance between Fermi edge and vacuum level is reduced.
At the metal-organic interface, the Fermi level position is defined by the metal substrate as depicted in Figure \ref{fig:intro}b. Therefore, the energy levels of the organic semiconductor need to receive a correction equal to the work function offset when referenced to the energy levels of the metal.
The LEIPES measurement, on the other hand, is intrinsically referenced to the surface vacuum level. Therefore, the vacuum level shift should not cause a shift of the LUMO as observed in the LEIPES measurement.
Even though, especially at very low coverages, the LUMO peak is quite weak, it was possible to determine onset energies that show a shift of the LUMO as well. This indicates a bandgap narrowing effect that is typically caused by the image charge potential at the metal-organic interface \cite{scottMetal2003}. 

\begin{figure}[h]
    \centering
    \includegraphics[width=1\linewidth]{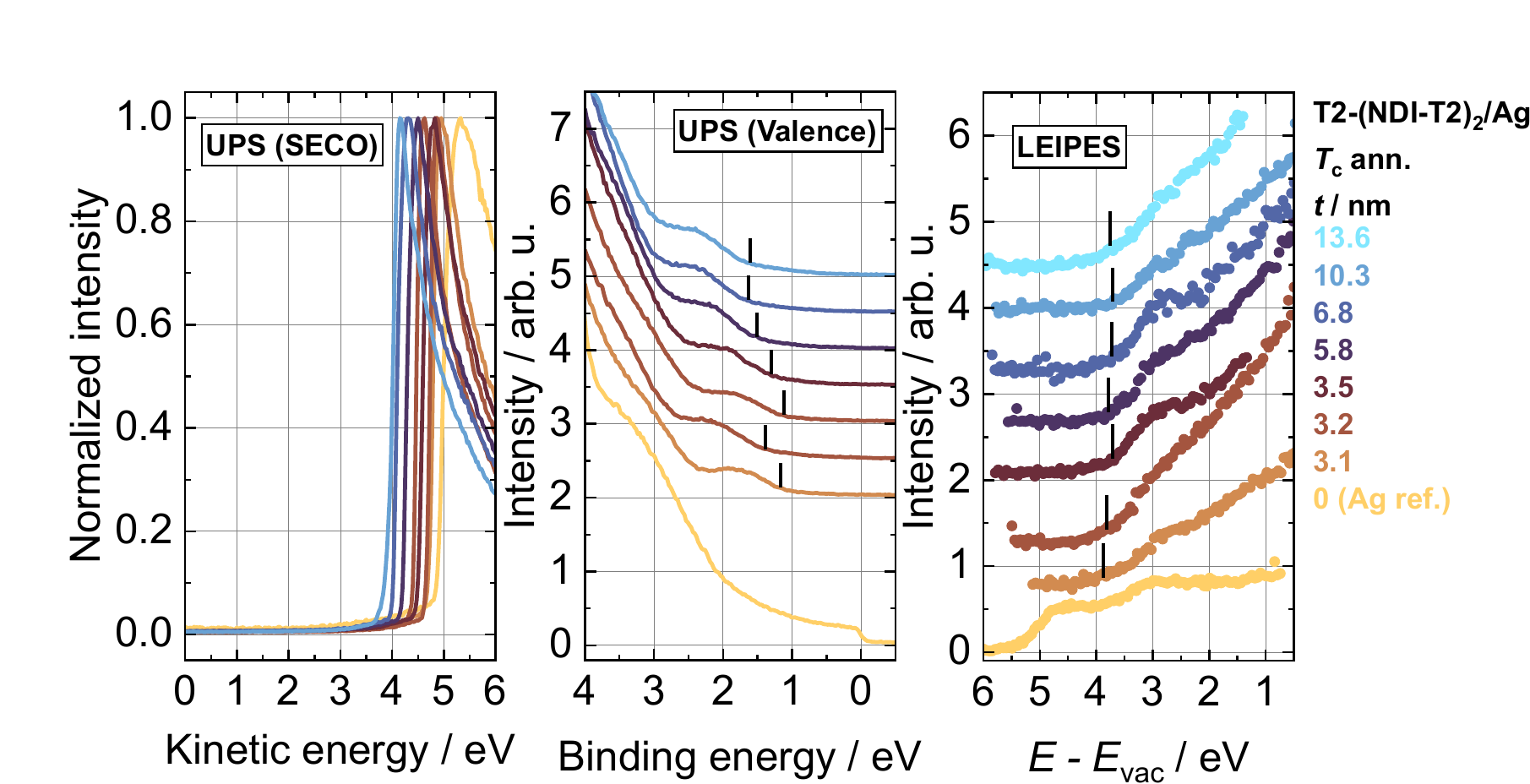}
    \caption{Comparative UPS and LEIPES spectra of $T_\text{c}$ annealed T2-(NDI-T2)$_2$/Ag at various film thicknesses. The black bars indicate HOMO and LUMO onset positions.}
    \label{fig:CompUPSLEIPES_TNT2Tc}
\end{figure}

The experiment is reiterated for a set of $T_{\text{c}}$ annealed T2-(NDI-T2)$_2$/Ag samples with varying film thickness for three main reasons. First, an improved crystallinity in comparison to the as-cast films might reduce spectral broadening related to disorder or less dense packing that can reduce overall conductivity of the sample and enhance charging effects. Secondly, an additional annealing step inside the UHV chamber can be performed without introducing significant additional changes to the organic film properties in order to remove volatile adsorbates from the ambient. Lastly, we wanted to verify whether the crystallization causes significant changes in the electronic structure of the organic films. For instance, an improved packing order could reduce localization of electron-hole pairs and thus effectively lower the exciton binding energy. Possible indications of such behavior lie already in the difference of energy shifts observed between as-cast and thermally crystallized oligomer films from XPS measurements. 
Exemplary UPS and LEIPES spectra of thermally crystallized T2-(NDI-T2)$_2$ films are depicted in Figure \ref{fig:CompUPSLEIPES_TNT2Tc}. The thickness range for these samples is a bit narrower than for the as-cast ones, but the general trend seems to be preserved. Moreover, it appears that the additional annealing step succeeded in improving the general quality of the acquired spectra. This could also be related to a more defined average molecular orientation after crystallization.

\begin{figure}
    \centering
    \includegraphics[width=1\linewidth]{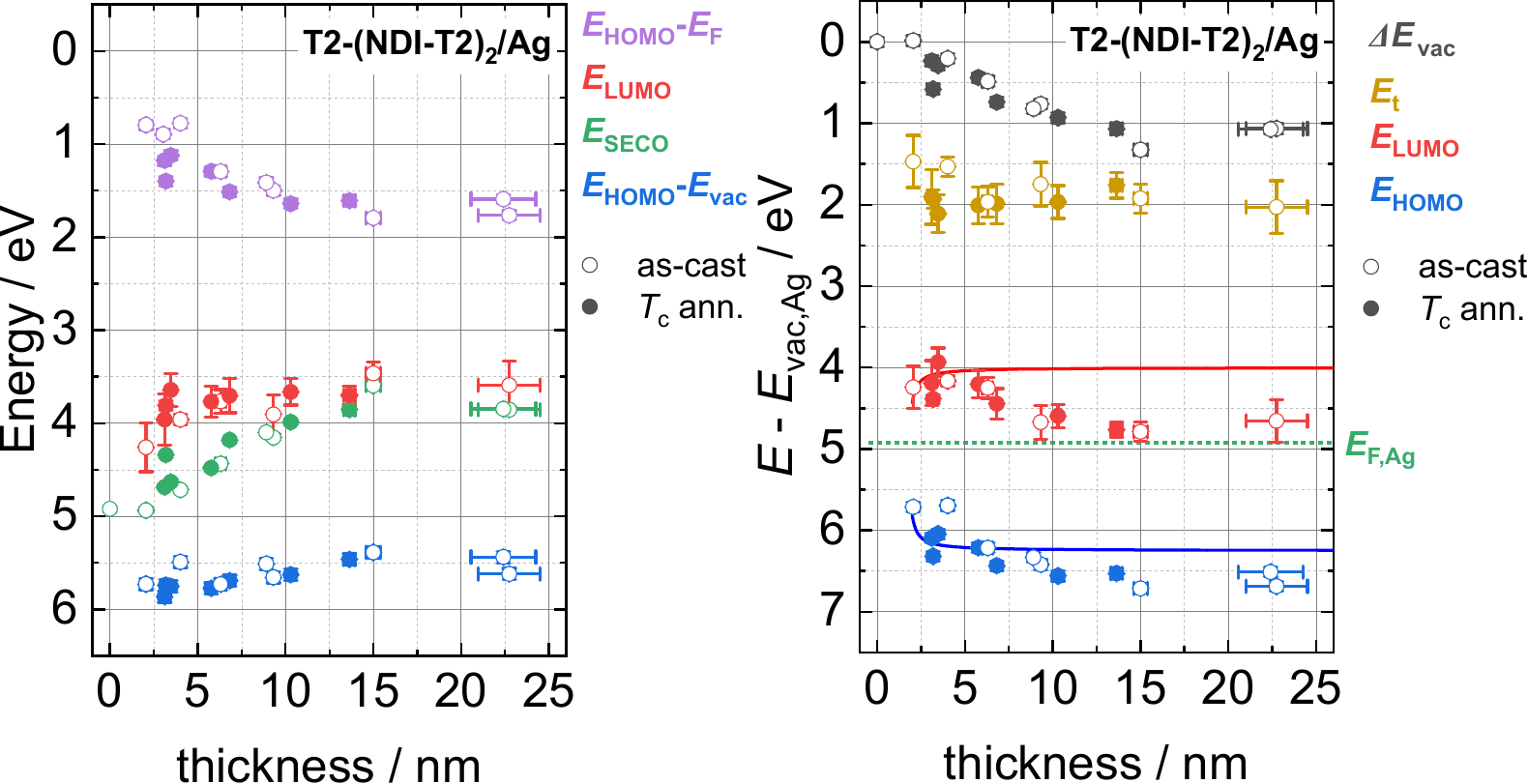}
    \caption{Energy diagrams of T2-(NDI-T2)$_2$/Ag in dependence on the film thickness showing left: as-measured energy parameters, \textit{i.e.} the HOMO onset with respect to the Fermi level, the HOMO and LUMO onset with respect to the surface vacuum level and the onset of the SECO; right: energy parameters referenced to the vacuun level of the Ag substrate by correcting for the vacuum level offset $\Delta E_\text{vac}$. Additionally, the thickness dependence of the transport bandgap $E_\text{t}$ is plotted on an absolute energy scale. Solid lines in the right diagram denote energies calculated from the image charge model.}
    \label{fig:energydiag}
\end{figure}

The onset of the HOMO and LUMO levels are determined by peak fitting according to the principles described in ref. \cite{zahnTransport2006}. The resulting parameters are plotted in dependence on the film thickness in Figure \ref{fig:energydiag}. 
The left diagram depicts the as-measured values of the LUMO onset, as well as the HOMO onset versus the Fermi edge and the surface vacuum level, \textit{i.e.} after adding the SECO onset energy that is also shown.
This diagram displays how the pronounced shift of the HOMO observed in Figures \ref{fig:CompUPSLEIPES_TNT2ac} and \ref{fig:CompUPSLEIPES_TNT2Tc} is largely compensated by a corresponding shift of the SECO. However, a small shift remains, similarly for the LUMO. For the latter, the most significant shift is observed at the lowest coverages, where evidence for transport bandgap narrowing is observed. It is also evident that the data of as-cast and $T_{\text{c}}$ annealed films seem to follow a similar trend within the margin of errors.
A weighted average of the onset energies for coverage above 5\,nm yields a HOMO at $5.57 \pm 0.12$\,eV and LUMO at $3.75 \pm 0.21$\,eV for as-cast T2-(NDI-T2)$_2$, and HOMO at $5.70 \pm 0.12$\,eV and LUMO at $3.77 \pm 0.16$\,eV after thermal crystallization. This is in surprisingly good agreement with CV measurements that determine the HOMO at 5.55\,eV and the LUMO at 3.74\,eV \cite{matsidikEvolutionLengthDependentProperties2023}.
The change in the HOMO energy upon thermal crystallization while the LUMO energy stays constant suggests an increase of the transport bandgap from 1.82\,eV to 1.93\,eV. The optical bandgap of T2-(NDI-T2)$_2$ films on SiO$_2$/Si based on the intersect between photoluminescence and optical absorption increases from 1.68\,eV to 1.73\,eV. Therefore, this suggests a marginal increase in exciton binding energy upon thermal crystallization.
At the lowest coverage, the transport bandgap becomes as small as 1.46\,eV meaning it narrows by approximately 0.4\,eV in the as-cast condition.

In order to track the interfacial band alignment, the determined energy levels need to be corrected for the difference between the SECO onsets of the Ag substrate and the oligomer films. This parameter correctly measures the position of the Fermi level with respect to the surface vacuum level. It varies with film thickness because it does not only contain the built-in potential defined by the work function difference of the two materials but also additional electron kinetic energy loss induced by other interfacial potentials, for instance, due to an interfacial dipole or a depletion layer.

The right diagram in Figure \ref{fig:energydiag} shows the energy levels of T2-(NDI-T2)$_2$/Ag after correction for the difference in the SECO onsets that corresponds to the vacuum level offset $\Delta E_{\text{vac}}$. In addition, the progression of the transport bandgap in dependence on the organic film thickness is shown on an absolute energy scale. It should be noted here that we assume that outliers in the diagram are caused by incorrectly estimated film thickness, similar to what was discussed with regard to Figure \ref{fig:XPSbandbend}. So, an according shift of these outliers on the thickness axis would likely correct the observed behavior but we kept the data points at the determined positions.
Motivated by the study of Aihara \textit{et al.} \cite{aiharaMetal2021}, we also attempted an estimate of the image charge effect, which we plotted as solid lines into the right diagram of Figure \ref{fig:energydiag}. The corresponding potential energy $U$ is given by

\begin{equation}
    U = -\dfrac{q^2}{16 \pi \varepsilon_0 \varepsilon_r r}.
\end{equation}

We assumed $q$ to be the elementary charge and estimated the relative permittivity of the dielectric environment $\varepsilon_r$ from the optical models in ref. \cite{ehmUniaxial2025} to be 2.75. The distance from the metal $r$ was offset by 1.7\,nm to match our data in the low thickness range. Such an offset seems plausible considering the size of the molecule and its side chains and an average angle of molecular orientation between $20 - 30^{\circ}$ with respect to the surface plane \cite{ehmUniaxial2025}.
If the image charge effect is compared to the movement of the HOMO and LUMO position, a gradual downward shift can be observed for both. The average offset at a thickness $>10$\,nm amounts to 0.30\,eV and 0.71\,eV for HOMO and LUMO, respectively.
Overall, the energy band alignment seems to be caused by the overlay of the image charge effect with interfacial band bending. At lowest coverage, the image charge narrows the transport bandgap by increasing the electron affinity of T2-(NDI-T2)$_2$ by approximately 0.4\,eV and the Fermi level is in the middle of the energy gap. The band bending saturates near a thickness of 10\,nm.
The band bending observed in XPS core-level measurements, as shown in Figure \ref{fig:XPSbandbend}, is intermediate to the ones observed in the frontier molecular orbitals spanning 0.4 - 0.6\,eV. This is likely due to screening of core-levels from the image charge effect, such that mostly the work function difference matters here. 

\section{Conclusions}

We studied the electronic structure of thin films of the discrete oligomer T2-(NDI-T2)$_2$ spin-coated on polycrystalline Ag as a function of film thickness. 

XPS was used to assess the chemical integrity of the organic films after deposition and thermal crystallization and to estimate the film thickness. Moreover, we observed a thickness-dependent shift of the oligomer core-levels, indicative of band bending.

An investigation of the thickness dependence of the onset energies of the frontier molecular orbitals using UPS and LEIPES revealed narrowing of the transport bandgap for ultra-thin films, and band bending that saturates at approximately 10\,nm from the interface. The HOMO and LUMO onsets of the as-cast oligomer films were determined at 5.57\,eV and 3.75\,eV, which yields a transport bandgap of 1.82\,eV. These are offset by less than $k_BT$ compared to values determined from cyclic voltammetry for the same materials \cite{matsidikEvolutionLengthDependentProperties2023}. In comparison to the polymer P(NDI2OD-T2), with a transport bandgap of 1.6\,eV and an optical bandgap of 1.45\,eV, the bandgaps of the oligomer are about 0.2\,eV larger, which is due to the equally lower LUMO of the oligomer \cite{fabianoOrientationDependent2013,chenNaphthalenedicarboximide2009a,yanHighmobility2009,qiSolution2012a}.

Thermal crystallization of the oligomer films led to no discernible effect on the band alignment behavior. However, thermal crystallization resulted in a small increase in the average HOMO onset energy in comparison to the as-cast condition.

The observation of measurable energy band alignment effects of the metal-organic contact in ambient-prepared films, highlights their relevance for the electronic structure characterization and for device engineering, independent of the preparation conditions.

\section*{Acknowledgments}
The authors thank the Deutsche Forschungsgemeinschaft (DFG) for funding this work (Research Unit FOR 5387 POPULAR, project no. 461909888)

\subsection*{Author Contributions}

\textbf{Alexander Ehm:} designed the experiments, protocols, coordinated experimental work, carried out the UPS, XPS, and LEIPES measurements, analyzed the resulting data, and drafted the manuscript.
\textbf{Rukiya Matsidik and Michael Sommer:} provided the oligomers used to prepare the studied thin films.
\textbf{Dietrich R. T. Zahn:} provided the experimental facilities and guidance in the analysis and interpretation of the acquired data.
All authors were involved in writing and correcting the manuscript.

\bibliographystyle{elsarticle-num}


\bibliography{references}

@ARTICLE{matsidikEvolutionLengthDependentProperties2023,
  title = {Evolution of {{Length-Dependent Properties}} of {{Discrete}} n-{{Type Oligomers Prepared}} via {{Scalable Direct Arylation}}},
  author = {Matsidik, Rukiya and Komber, Hartmut and Brinkmann, Martin and Schellhammer, Karl Sebastian and Ortmann, Frank and Sommer, Michael},
  year = 2023,
  month = apr,
  journal = {Journal of the American Chemical Society},
  volume = {145},
  number = {15},
  pages = {8430--8444},
  publisher = {American Chemical Society},
  issn = {0002-7863},
  doi = {10.1021/jacs.3c00058},
  url = {https://doi.org/10.1021/jacs.3c00058},
  urldate = {2023-04-25}
}

@article{erdmanLowvoltage1982,
  title = {Low-voltage, High-current Electron Gun},
  author = {Erdman, Peter W. and Zipf, Edward C.},
  year = 1982,
  month = feb,
  journal = {Review of Scientific Instruments},
  volume = {53},
  number = {2},
  pages = {225--227},
  issn = {0034-6748},
  doi = {10.1063/1.1136932},
  url = {https://doi.org/10.1063/1.1136932},
  urldate = {2026-09-10}
}

@article{yoshidaPrinciple2015,
  title = {Principle and Application of Low Energy Inverse Photoemission Spectroscopy: {{A}} New Method for Measuring Unoccupied States of Organic Semiconductors},
  shorttitle = {Principle and Application of Low Energy Inverse Photoemission Spectroscopy},
  author = {Yoshida, Hiroyuki},
  year = 2015,
  month = oct,
  journal = {Journal of Electron Spectroscopy and Related Phenomena},
  series = {Organic {{Electronics}}},
  volume = {204},
  pages = {116--124},
  issn = {0368-2048},
  doi = {10.1016/j.elspec.2015.07.003},
  url = {https://www.sciencedirect.com/science/article/pii/S0368204815001486},
  urldate = {2026-09-10}
}

@article{jablonskiEvaluationProceduresOverlayer2019,
  title = {Evaluation of Procedures for Overlayer Thickness Determination from {{XPS}} Intensities},
  author = {Jablonski, A.},
  year = 2019,
  month = oct,
  journal = {Surface Science},
  volume = {688},
  pages = {14--24},
  issn = {00396028},
  doi = {10.1016/j.susc.2019.05.004},
  url = {https://linkinghub.elsevier.com/retrieve/pii/S0039602819302535},
  urldate = {2025-03-06},
  langid = {english}
}

@article{cumpsonElastic1997a,
  title = {Elastic {{Scattering Corrections}} in {{AES}} and {{XPS}}. {{II}}. {{Estimating Attenuation Lengths}} and {{Conditions Required}} for Their {{Valid Use}} in {{Overlayer}}/{{Substrate Experiments}}},
  author = {Cumpson, P. J. and Seah, M. P.},
  year = 1997,
  month = jun,
  journal = {Surface and Interface Analysis},
  volume = {25},
  number = {6},
  pages = {430--446},
  issn = {0142-2421, 1096-9918},
  doi = {10.1002/(SICI)1096-9918(199706)25:6<430::AID-SIA254>3.0.CO;2-7},
  url = {https://onlinelibrary.wiley.com/doi/10.1002/(SICI)1096-9918(199706)25:6{$<$}430::AID-SIA254{$>$}3.0.CO;2-7},
  urldate = {2026-09-14},
  copyright = {http://doi.wiley.com/10.1002/tdm\_license\_1.1},
  langid = {english}
}

@article{ehmUniaxial2025,
  title = {Uniaxial {{Molecular Alignment}} in {{Thin Films Composed}} of {{Discrete NDI-T2 Oligomers Investigated}} by {{Variable-Angle Spectroscopic}} and {{Imaging Ellipsometry}}},
  author = {Ehm, Alexander and Bortchagovsky, Eugene and Matsidik, Rukiya and Sommer, Michael and Zahn, Dietrich R. T.},
  year = 2025,
  journal = {physica status solidi (b)},
  volume = {262},
  number = {10},
  pages = {2400202},
  issn = {1521-3951},
  doi = {10.1002/pssb.202400202},
  url = {https://onlinelibrary.wiley.com/doi/abs/10.1002/pssb.202400202},
  urldate = {2026-09-16},
  langid = {english}
}

@article{yehAtomic1985,
  title = {Atomic Subshell Photoionization Cross Sections and Asymmetry Parameters: 1 {$\leq$} {{{\emph{Z}}}} {$\leq$} 103},
  shorttitle = {Atomic Subshell Photoionization Cross Sections and Asymmetry Parameters},
  author = {Yeh, J. J. and Lindau, I.},
  year = 1985,
  month = jan,
  journal = {Atomic Data and Nuclear Data Tables},
  volume = {32},
  number = {1},
  pages = {1--155},
  issn = {0092-640X},
  doi = {10.1016/0092-640X(85)90016-6},
  url = {https://www.sciencedirect.com/science/article/pii/0092640X85900166},
  urldate = {2026-09-16}
}

@article{scottMetal2003,
  title = {Metal--Organic Interface and Charge Injection in Organic Electronic Devices},
  author = {Scott, J. Campbell},
  year = 2003,
  month = may,
  journal = {Journal of Vacuum Science \& Technology A: Vacuum, Surfaces, and Films},
  volume = {21},
  number = {3},
  pages = {521--531},
  issn = {0734-2101, 1520-8559},
  doi = {10.1116/1.1559919},
  url = {https://pubs.aip.org/jva/article/21/3/521/243483/Metal-organic-interface-and-charge-injection-in},
  urldate = {2026-09-17},
  langid = {english}
}

@article{sugieDependenceExcitonBinding2023,
  title = {Dependence of {{Exciton Binding Energy}} on {{Bandgap}} of {{Organic Semiconductors}}},
  author = {Sugie, Ai and Nakano, Kyohei and Tajima, Keisuke and Osaka, Itaru and Yoshida, Hiroyuki},
  year = 2023,
  month = dec,
  journal = {The Journal of Physical Chemistry Letters},
  volume = {14},
  number = {50},
  pages = {11412--11420},
  publisher = {American Chemical Society},
  doi = {10.1021/acs.jpclett.3c02863},
  url = {https://doi.org/10.1021/acs.jpclett.3c02863},
  urldate = {2024-11-17}
}

@article{twarowskiEnergy1982,
  title = {Energy Level Bending at Molecular Crystal Surfaces},
  author = {Twarowski, Allen J.},
  year = 1982,
  month = aug,
  journal = {The Journal of Chemical Physics},
  volume = {77},
  number = {3},
  pages = {1458--1460},
  issn = {0021-9606},
  doi = {10.1063/1.443973},
  url = {https://doi.org/10.1063/1.443973},
  urldate = {2026-09-17}
}

@article{aiharaMetal2021,
  title = {Metal Screening Effect on Energy Levels at Metal/Organic Interface: {{Precise}} Determination of Screening Energy Using Photoelectron and Inverse-Photoelectron Spectroscopies},
  shorttitle = {Metal Screening Effect on Energy Levels at Metal/Organic Interface},
  author = {Aihara, Takumi and {Abd-Rahman}, Syed A. and Yoshida, Hiroyuki},
  year = 2021,
  month = aug,
  journal = {Physical Review B},
  volume = {104},
  number = {8},
  pages = {085305},
  issn = {2469-9950, 2469-9969},
  doi = {10.1103/PhysRevB.104.085305},
  url = {https://link.aps.org/doi/10.1103/PhysRevB.104.085305},
  urldate = {2026-09-22},
  langid = {english}
}

@article{zahnTransport2006,
  title = {The Transport Gap of Organic Semiconductors Studied Using the Combination of Direct and Inverse Photoemission},
  author = {Zahn, Dietrich R. T. and Gavrila, Gianina N. and Gorgoi, Mihaela},
  year = 2006,
  month = jun,
  journal = {Chemical Physics},
  series = {Electronic {{Processes}} in {{Organic Solids}}},
  volume = {325},
  number = {1},
  pages = {99--112},
  issn = {0301-0104},
  doi = {10.1016/j.chemphys.2006.02.003},
  url = {https://www.sciencedirect.com/science/article/pii/S0301010406000917},
  urldate = {2026-09-17}
}

@article{doseVUV1977,
  title = {{{VUV}} Isochromat Spectroscopy},
  author = {Dose, V.},
  year = 1977,
  month = sep,
  journal = {Applied Physics},
  volume = {14},
  number = {1},
  pages = {117--118},
  issn = {0340-3793, 1432-0649},
  doi = {10.1007/BF00882639},
  url = {http://link.springer.com/10.1007/BF00882639},
  urldate = {2026-09-23},
  copyright = {http://www.springer.com/tdm},
  langid = {english}
}

@article{hiroseChemistry1996,
  title = {Chemistry and Electronic Properties of Metal-Organic Semiconductor Interfaces: {{Al}}, {{Ti}}, {{In}}, {{Sn}}, {{Ag}}, and {{Au}} on {{PTCDA}}},
  shorttitle = {Chemistry and Electronic Properties of Metal-Organic Semiconductor Interfaces},
  author = {Hirose, Y. and Kahn, A. and Aristov, V. and Soukiassian, P. and Bulovic, V. and Forrest, S. R.},
  year = 1996,
  month = nov,
  journal = {Physical Review B},
  volume = {54},
  number = {19},
  pages = {13748--13758},
  publisher = {American Physical Society},
  doi = {10.1103/PhysRevB.54.13748},
  url = {https://link.aps.org/doi/10.1103/PhysRevB.54.13748},
  urldate = {2026-09-23}
}

@article{roccoUnoccupied1990,
  title = {Unoccupied Electronic Structure of Phthalocyanine Films},
  author = {Rocco, M. L. M. and Frank, K.-H. and Yannoulis, P. and Koch, E.-E.},
  year = 1990,
  month = nov,
  journal = {The Journal of Chemical Physics},
  volume = {93},
  number = {9},
  pages = {6859--6864},
  issn = {0021-9606},
  doi = {10.1063/1.458918},
  url = {https://doi.org/10.1063/1.458918},
  urldate = {2026-09-23}
}

@article{knupferExciton2003,
  title = {Exciton Binding Energies in Organic Semiconductors},
  author = {Knupfer, M.},
  year = 2003,
  month = oct,
  journal = {Applied Physics A},
  volume = {77},
  number = {5},
  pages = {623--626},
  issn = {1432-0630},
  doi = {10.1007/s00339-003-2182-9},
  url = {https://doi.org/10.1007/s00339-003-2182-9},
  urldate = {2026-09-23},
  langid = {english}
}

@article{hillChargeseparation2000,
  title = {Charge-Separation Energy in Films of {$\pi$}-Conjugated Organic Molecules},
  author = {Hill, I. G. and Kahn, A. and Soos, Z. G. and Pascal, R. A., Jr},
  year = 2000,
  month = sep,
  journal = {Chemical Physics Letters},
  volume = {327},
  number = {3},
  pages = {181--188},
  issn = {0009-2614},
  doi = {10.1016/S0009-2614(00)00882-4},
  url = {https://www.sciencedirect.com/science/article/pii/S0009261400008824},
  urldate = {2026-09-23}
}

@article{knupferElectronic2004,
  title = {Electronic Properties of Interfaces between Model Organic Semiconductors and Metals},
  author = {Knupfer, Martin and Peisert, Heiko},
  year = 2004,
  journal = {physica status solidi (a)},
  volume = {201},
  number = {6},
  pages = {1055--1074},
  issn = {1521-396X},
  doi = {10.1002/pssa.200304332},
  url = {https://onlinelibrary.wiley.com/doi/abs/10.1002/pssa.200304332},
  urldate = {2026-09-23},
  langid = {english}
}

@article{tsutsumiUnoccupied2002,
  title = {Unoccupied Electronic States in a Hexatriacontane Thin Film Studied by Inverse Photoemission Spectroscopy},
  author = {Tsutsumi, Kiyohiko and Yoshida, Hiroyuki and Sato, Naoki},
  year = 2002,
  month = aug,
  journal = {Chemical Physics Letters},
  volume = {361},
  number = {5},
  pages = {367--373},
  issn = {0009-2614},
  doi = {10.1016/S0009-2614(02)00990-9},
  url = {https://www.sciencedirect.com/science/article/pii/S0009261402009909},
  urldate = {2026-09-23}
}

@article{liImpact2014,
  title = {The Impact of Inverse Photoemission Spectroscopy Measurements on Regioregular Poly(3-Hexylthiophene) Films},
  author = {Li, Zhi and Sun, Siqi and Li, Xiao and Schlaf, Rudy},
  year = 2014,
  month = jan,
  journal = {Applied Physics Letters},
  volume = {104},
  number = {2},
  pages = {021606},
  issn = {0003-6951},
  doi = {10.1063/1.4862327},
  url = {https://doi.org/10.1063/1.4862327},
  urldate = {2026-09-23}
}

@article{arminHistory2021,
  title = {A {{History}} and {{Perspective}} of {{Non-Fullerene Electron Acceptors}} for {{Organic Solar Cells}}},
  author = {Armin, Ardalan and Li, Wei and Sandberg, Oskar J. and Xiao, Zuo and Ding, Liming and Nelson, Jenny and Neher, Dieter and Vandewal, Koen and Shoaee, Safa and Wang, Tao and Ade, Harald and Heum{\"u}ller, Thomas and Brabec, Christoph and Meredith, Paul},
  year = 2021,
  journal = {Advanced Energy Materials},
  volume = {11},
  number = {15},
  pages = {2003570},
  issn = {1614-6840},
  doi = {10.1002/aenm.202003570},
  url = {https://onlinelibrary.wiley.com/doi/abs/10.1002/aenm.202003570},
  urldate = {2026-06-18},
  copyright = {\copyright{} 2021 Wiley-VCH GmbH},
  langid = {english}
}

@article{zhangRenewed2022,
  title = {Renewed {{Prospects}} for {{Organic Photovoltaics}}},
  author = {Zhang, Guichuan and Lin, Francis R. and Qi, Feng and Heum{\"u}ller, Thomas and Distler, Andreas and Egelhaaf, Hans-Joachim and Li, Ning and Chow, Philip C. Y. and Brabec, Christoph J. and Jen, Alex K.-Y. and Yip, Hin-Lap},
  year = 2022,
  month = sep,
  journal = {Chemical Reviews},
  volume = {122},
  number = {18},
  pages = {14180--14274},
  publisher = {American Chemical Society},
  issn = {0009-2665},
  doi = {10.1021/acs.chemrev.1c00955},
  url = {https://doi.org/10.1021/acs.chemrev.1c00955},
  urldate = {2026-06-18}
}

@article{chenOrganic2025,
  title = {Organic Solar Cells with 20.82\% Efficiency and High Tolerance of Active Layer Thickness through Crystallization Sequence Manipulation},
  author = {Chen, Haiyang and Huang, Yuting and Zhang, Rui and Mou, Hongyu and Ding, Junyuan and Zhou, Jiadong and Wang, Zukun and Li, Hongxiang and Chen, Weijie and Zhu, Juan and Cheng, Qinrong and Gu, Hao and Wu, Xiaoxiao and Zhang, Tianjiao and Wang, Yingyi and Zhu, Haiming and Xie, Zengqi and Gao, Feng and Li, Yaowen and Li, Yongfang},
  year = 2025,
  month = mar,
  journal = {Nature Materials},
  volume = {24},
  number = {3},
  pages = {444--453},
  publisher = {Nature Publishing Group},
  issn = {1476-4660},
  doi = {10.1038/s41563-024-02062-0},
  url = {https://www.nature.com/articles/s41563-024-02062-0},
  urldate = {2026-06-19},
  copyright = {2025 The Author(s), under exclusive licence to Springer Nature Limited},
  langid = {english}
}

@article{jiangNonfullerene2024,
  title = {Non-Fullerene Acceptor with Asymmetric Structure and Phenyl-Substituted Alkyl Side Chain for 20.2\% Efficiency Organic Solar Cells},
  author = {Jiang, Yuanyuan and Sun, Shaoming and Xu, Renjie and Liu, Feng and Miao, Xiaodan and Ran, Guangliu and Liu, Kerui and Yi, Yuanping and Zhang, Wenkai and Zhu, Xiaozhang},
  year = 2024,
  month = aug,
  journal = {Nature Energy},
  volume = {9},
  number = {8},
  pages = {975--986},
  publisher = {Nature Publishing Group},
  issn = {2058-7546},
  doi = {10.1038/s41560-024-01557-z},
  url = {https://www.nature.com/articles/s41560-024-01557-z},
  urldate = {2026-06-19},
  copyright = {2024 The Author(s), under exclusive licence to Springer Nature Limited},
  langid = {english}
}

@article{chenNaphthalenedicarboximide2009a,
  title = {Naphthalenedicarboximide- vs {{Perylenedicarboximide-Based Copolymers}}. {{Synthesis}} and {{Semiconducting Properties}} in {{Bottom-Gate N-Channel Organic Transistors}}},
  author = {Chen, Zhihua and Zheng, Yan and Yan, He and Facchetti, Antonio},
  year = 2009,
  month = jan,
  journal = {Journal of the American Chemical Society},
  volume = {131},
  number = {1},
  pages = {8--9},
  issn = {0002-7863},
  doi = {10.1021/ja805407g},
  url = {https://doi.org/10.1021/ja805407g},
  urldate = {2026-09-23}
}

@article{guoConjugated2008a,
  title = {Conjugated {{Polymers}} from {{Naphthalene Bisimide}}},
  author = {Guo, Xugang and Watson, Mark D.},
  year = 2008,
  month = dec,
  journal = {Organic Letters},
  volume = {10},
  number = {23},
  pages = {5333--5336},
  issn = {1523-7060},
  doi = {10.1021/ol801918y},
  url = {https://doi.org/10.1021/ol801918y},
  urldate = {2026-09-23}
}

@article{kroemerNobel2001,
  title = {Nobel {{Lecture}}: {{Quasielectric}} Fields and Band Offsets: Teaching Electrons New Tricks},
  shorttitle = {Nobel {{Lecture}}},
  author = {Kroemer, Herbert},
  year = 2001,
  month = oct,
  journal = {Reviews of Modern Physics},
  volume = {73},
  number = {3},
  pages = {783--793},
  publisher = {American Physical Society},
  doi = {10.1103/RevModPhys.73.783},
  url = {https://link.aps.org/doi/10.1103/RevModPhys.73.783},
  urldate = {2026-09-23}
}

@article{nahidUnconventional2017,
  title = {Unconventional {{Molecular Weight Dependence}} of {{Charge Transport}} in the {{High Mobility}} N-Type {{Semiconducting Polymer P}}({{NDI2OD-T2}})},
  author = {Nahid, Masrur M. and Matsidik, Rukiya and Welford, Adam and Gann, Eliot and Thomsen, Lars and Sommer, Michael and McNeill, Christopher R.},
  year = 2017,
  journal = {Advanced Functional Materials},
  volume = {27},
  number = {9},
  pages = {1604744},
  issn = {1616-3028},
  doi = {10.1002/adfm.201604744},
  url = {https://onlinelibrary.wiley.com/doi/abs/10.1002/adfm.201604744},
  urldate = {2026-11-25},
  copyright = {\copyright{} 2017 WILEY-VCH Verlag GmbH \& Co. KGaA, Weinheim},
  langid = {english}
}

@article{porzioPacking2014,
  title = {On the Packing and the Orientation of {{P}}({{NDI2OD-T2}}) at Low Molecular Weight},
  author = {Porzio, W. and Scavia, G. and Barba, L. and Arrighetti, G. and McNeill, C. R.},
  year = 2014,
  month = dec,
  journal = {European Polymer Journal},
  volume = {61},
  pages = {172--185},
  issn = {0014-3057},
  doi = {10.1016/j.eurpolymj.2014.10.005},
  url = {https://www.sciencedirect.com/science/article/pii/S0014305714003565},
  urldate = {2026-11-25}
}

@article{leiControlling2017,
  title = {Controlling Molecular Weight of Naphthalenediimide-Based Polymer Acceptor {{P}}({{NDI2OD-T2}}) for High Performance All-Polymer Solar Cells},
  author = {Lei, Yu and Sun, Jianxia and Yuan, Jianyu and Gu, Jinan and Ding, Guanqun and Ma, Wanli},
  year = 2017,
  month = may,
  journal = {Journal of Materials Science \& Technology},
  volume = {33},
  number = {5},
  pages = {411--417},
  issn = {1005-0302},
  doi = {10.1016/j.jmst.2016.06.028},
  url = {https://www.sciencedirect.com/science/article/pii/S1005030216302584},
  urldate = {2026-11-25}
}

@software{thermo_avantage,
  author       = {{Thermo Fisher Scientific}},
  title        = {Thermo Scientific Avantage Data System},
  version      = {5.962},
  year         = {2016},
  organization = {Thermo Fisher Scientific},
  address      = {Waltham, MA},
  url          = {https://www.thermofisher.com}
}

@article{haiduTransportBandGap2014,
  title = {Transport Band Gap Opening at Metal--Organic Interfaces},
  author = {Haidu, Francisc and Salvan, Georgeta and Zahn, Dietrich R. T. and Smykalla, Lars and Hietschold, Michael and Knupfer, Martin},
  year = 2014,
  month = jul,
  journal = {Journal of Vacuum Science \& Technology A: Vacuum, Surfaces, and Films},
  volume = {32},
  number = {4},
  publisher = {American Vacuum Society},
  issn = {0734-2101, 1520-8559},
  doi = {10.1116/1.4882857},
  url = {https://pubs.aip.org/jva/article/32/4/040602/244926/Transport-band-gap-opening-at-metal-organic},
  urldate = {2025-07-18},
  langid = {english}
}

@article{fabianoOrientationDependent2013,
  title = {Orientation-{{Dependent Electronic Structures}} and {{Charge Transport Mechanisms}} in {{Ultrathin Polymeric}} n-{{Channel Field-Effect Transistors}}},
  author = {Fabiano, Simone and Yoshida, Hiroyuki and Chen, Zhihua and Facchetti, Antonio and Loi, Maria Antonietta},
  year = 2013,
  month = may,
  journal = {ACS Applied Materials \& Interfaces},
  volume = {5},
  number = {10},
  pages = {4417--4422},
  issn = {1944-8244, 1944-8252},
  doi = {10.1021/am400786c},
  url = {https://pubs.acs.org/doi/10.1021/am400786c},
  urldate = {2026-12-15},
  langid = {english}
}

@article{yanHighmobility2009,
  title = {A High-Mobility Electron-Transporting Polymer for Printed Transistors},
  author = {Yan, He and Chen, Zhihua and Zheng, Yan and Newman, Christopher and Quinn, Jordan R. and D{\"o}tz, Florian and Kastler, Marcel and Facchetti, Antonio},
  year = 2009,
  month = feb,
  journal = {Nature},
  volume = {457},
  number = {7230},
  pages = {679--686},
  publisher = {Nature Publishing Group},
  issn = {1476-4687},
  doi = {10.1038/nature07727},
  url = {https://www.nature.com/articles/nature07727},
  urldate = {2026-12-15},
  copyright = {2009 Macmillan Publishers Limited. All rights reserved},
  langid = {english}
}

@article{qiSolution2012a,
  title = {Solution Doping of Organic Semiconductors Using Air-Stable n-Dopants},
  author = {Qi, Yabing and Mohapatra, Swagat K. and Bok Kim, Sang and Barlow, Stephen and Marder, Seth R. and Kahn, Antoine},
  year = 2012,
  month = feb,
  journal = {Applied Physics Letters},
  volume = {100},
  number = {8},
  pages = {083305},
  issn = {0003-6951, 1077-3118},
  doi = {10.1063/1.3689760},
  url = {https://pubs.aip.org/apl/article/100/8/083305/23758/Solution-doping-of-organic-semiconductors-using},
  urldate = {2026-12-15},
  langid = {english}
}




\end{document}